\documentclass[aps,prx,twocolumn,superscriptaddress]{revtex4-2}

\usepackage{amsmath,amssymb,bm}
\usepackage{booktabs}
\usepackage{graphicx}
\usepackage{hyperref}
\usepackage{xcolor}

\hypersetup{
  colorlinks=true,
  linkcolor=blue!55!black,
  citecolor=blue!55!black,
  urlcolor=blue!55!black
}

\newcommand{\amax}{A_{\max}}
\newcommand{\rhof}{\rho_{\mathrm f}}
\newcommand{\Tpw}{T_{\mathrm{pw}}}
\newcommand{\Tpeak}{T_{\mathrm{pw}}^{*}}
\newcommand{\djs}{D_{\mathrm{JS}}}
\newcommand{\dkl}{D_{\mathrm{KL}}}

\begin{document}

\title{Transfer entropy and fragmentation in a charged nuclear lattice gas}

% Verify the author order, affiliations, and corresponding-author email before submission.
\author{Bonan Zhang}
\email[Contact author: ]{bnzhang@imnu.edu.cn}
\affiliation{College of Physics and Electronic Information, Inner Mongolia Normal University, Hohhot 010000, China}
\author{Daize Li}
\email[Contact author: ]{daize.li@studenti.unipd.it}
\affiliation{Department of Physics and Astronomy "Galileo Galilei", University of Padova, Via Marzolo 8, 35131 Padova, Italy}
\author{Ying Zhang}
\affiliation{College of Physics and Electronic Information, Inner Mongolia Normal University, Hohhot 010000, China}
\author{Yifei Liu}
\affiliation{State Key Laboratory of Intelligent Construction and Healthy Operation and Maintenance of Deep Underground Engineering, Shenzhen University, Shenzhen 518060, China}

%\date{6 November 2026}

\begin{abstract}
We use nearest-neighbor transfer entropy to study how local rearrangements in a charged nuclear lattice gas relate to fragmentation.
We simulate $^{129}$Xe and $^{129}$Sn at five freeze-out densities using canonical Metropolis sampling.
In all ten scans, the nearest-neighbor transfer entropy peaks 0.1--0.7 MeV below the maximum of the fragment multiplicity entropy and 0.2--0.9 MeV below the Zipf marker.
The heat-capacity peak can fall on either side of the transfer-entropy peak.
At the transfer-entropy peak, a neighbor provides the greatest predictive gain for sites with two to four occupied neighbors. Such sites can occur at cluster boundaries, although coordination alone cannot identify a surface.
This ordering depends on correlations over one Monte Carlo sweep and cannot establish a time sequence for nuclear breakup.
\end{abstract}

\maketitle

\section{Introduction}

When a hot nucleus expands, at what point does a dense residue give way to a collection of smaller fragments?
This question connects the nuclear liquid--gas transition to the equation of state (EOS) of matter below saturation density. Heavy-ion collisions let us study how finite, charged systems break up in this regime \cite{BorderieRivet2008,BorderieFrankland2019}. The same physics matters for the composition of dilute supernova matter \cite{HempelSchaffner2010}.
For example, light-cluster yields in heavy-ion collisions have been used to test low-density equations of state and to constrain how the surrounding medium affects cluster formation \cite{Qin2012,Pais2020}.

In infinite symmetric nuclear matter without Coulomb forces, the liquid--gas coexistence line ends at a critical point.
Early Hartree--Fock calculations linked its location to nuclear incompressibility and other bulk properties \cite{Jaqaman1983}. Microscopic calculations \cite{Yang2019,Yang2021,Carbone2018} and lattice effective field theory \cite{Lu2020,Agar2026} have since explored its sensitivity to the nuclear interaction. In asymmetric matter, the coexisting phases can differ in proton fraction \cite{MullerSerot1995}.

In a finite nucleus, the surface and the Coulomb force modify the thermal response. Sauer, Chandra, and Mosel separated the surface and bulk contributions \cite{Sauer1976}.
Jaqaman et al.\ found that finite size and Coulomb repulsion lowered the transition temperature in their model \cite{Jaqaman1984}.
In a collision, the expansion history also matters. Bertsch and Siemens proposed that breakup could begin when adiabatically expanding nuclear matter becomes mechanically unstable \cite{BertschSiemens1983}.
An excess of similar-sized fragments has since been investigated as a possible trace of spinodal decomposition \cite{Chomaz2004,Borderie2018}.

Finn et al.\ found that a power law described fragment mass yields in proton-induced reactions on krypton and xenon \cite{Finn1982}. Fisher's droplet model links cluster yields to condensation \cite{Fisher1967}.
In this context, Panagiotou et al.\ interpreted intermediate-mass fragment emission as possible evidence for a liquid--gas transition \cite{Panagiotou1984}.
Campi studied how the second moment of the fragment-size distribution varied with multiplicity \cite{Campi1988}. The EOS Collaboration later extracted critical exponents from moments of charged-fragment distributions in the breakup of gold nuclei \cite{Gilkes1994}.

How reliably do these signals locate the transition?
In finite lattice gases, apparent critical scaling can arise within the coexistence region \cite{Gulminelli1999}, and largest-cluster fluctuations depend on system size \cite{Carmona2002}.
Caloric curves \cite{Pochodzalla1995,NatowitzCaloric2002} complement measurements of fragment yields and fluctuations \cite{Wada2019,Brzychczyk2018}. Experiments have also tested for bimodality in the heaviest fragment charge \cite{Bonnet2009} and Coulomb-corrected scaling \cite{Elliott2002}. Inferring a bulk critical temperature requires care with thermometry, finite size, and Coulomb effects \cite{Xiao2024,Natowitz2002,Elliott2013}.

Statistical multifragmentation models describe breakup through ensembles of fragment partitions \cite{Bondorf1995}.
Microscopic approaches also follow the processes by which fragments form \cite{RichertWagner2001}. Here we use a lattice gas, whose neutral one-component version maps onto the Ising model \cite{LeeYang1952}.
The model lets us calculate thermal and fragment observables for the same ensemble \cite{PanDasGupta1995,DasGuptaPan1996,Borg1999}. In its charged two-component version, only unlike nearest neighbors attract, and all proton pairs repel \cite{PanDasGupta1998,Gulminelli2003}.
For 129 particles, earlier work found a low-temperature region where compact and fissionlike configurations compete, in addition to the liquid--gas transition region \cite{Lehaut2010}.
We therefore examine low-temperature maxima separately.

The proton fraction matters as well.
Studies of Xe isotopes have traced the dependence of fragment fluctuations and multiplicity entropy on isospin \cite{MaIsospin1999}. Calculations of isoscaling have explored the roles of temperature, density, and the interaction between unlike particles \cite{MaIsoscaling2004,Su2008}.
With Coulomb repulsion included, the largest fragment can retain information about the symmetry energy that is less apparent in inclusive yields \cite{Lehaut2009}.

For $^{129}$Xe, Ma used the entropy of the multiplicity distribution and a Zipf-like relation between fragment mass and rank as indicators of the liquid--gas transition \cite{Ma1999}.
Related calculations compared fluctuations and changes in the mean fragment yields at several densities \cite{Ma2001}. Both approaches describe the resulting partitions.
The sequence of configurations suggests a different question. Once we know the current state of a site, how much does one neighbor tell us about its state one sweep later?
Transfer entropy measures this gain \cite{Schreiber2000}.

Kinetic Ising models illustrate why the choice of information measure matters.
With Glauber dynamics, Barnett et al.\ found that pairwise transfer entropy peaked at the critical point, whereas global transfer entropy peaked in the disordered phase \cite{Barnett2013}. A variational calculation reproduced the qualitative behavior near the transition \cite{Kiwata2020}. In a R\'enyi formulation, both peaks lay on the disordered side \cite{Deng2014}.
Even for two neighbors, the information they supply jointly can peak at a different temperature from the information they share \cite{Marinazzo2019}.

Local transfer entropy can pick out coherent structures in cellular automata \cite{Lizier2008}, and work on first-order Potts transitions has linked information flow to cluster interfaces \cite{Brown2022}. Vacancies and proton--neutron bonds give sites in a nuclear lattice gas a wider range of local environments.
We use the number of occupied neighbors to ask which environments carry the strongest signal.

We compare $^{129}$Xe and $^{129}$Sn at five common freeze-out densities.
Replacing four protons in Xe by neutrons leaves the mass number and lattice volume unchanged at a given density.
It changes both the Coulomb energy and the number of possible proton--neutron pairs. The Hamiltonian contains no shell term, so the comparison cannot probe the $Z=50$ shell closure.

We first compare the transfer-entropy peak with the heat-capacity and fragmentation markers.
We then resolve the signal by local coordination and examine how the statistics of local changes evolve as the system approaches its production regime.
For both nuclei at every density studied, the transfer-entropy peak lies below the multiplicity-entropy and Zipf markers on the temperature grid. The order of the heat-capacity and transfer-entropy peaks varies across the scans.

\section{Model and numerical protocol}

\subsection{Charged two-component lattice gas}

Each site $i$ of an open $L^3$ simple-cubic lattice has state
\begin{equation}
 s_i\in\{0,p,n\},
\end{equation}
where 0 denotes a vacancy.
We keep the proton and neutron numbers fixed.
The configurational energy contains a nuclear part and a Coulomb part,
\begin{align}
 U &= U_{\mathrm{nuc}}+U_C,\label{eq:potential}\\
 U_{\mathrm{nuc}} &= \sum_{\langle ij\rangle}\epsilon_{s_i s_j},\\
 U_C &= \sum_{\substack{i<j\\s_i=s_j=p}}\frac{k_C}{r_{ij}}.
\end{align}
The nuclear sum counts each nearest-neighbor pair once. A vacancy does not interact with other sites, and
\begin{equation}
 \epsilon_{pn}=\epsilon_{np}=-5.33~\mathrm{MeV},\qquad
 \epsilon_{pp}=\epsilon_{nn}=0.
\end{equation}
We use a lattice spacing of $a=1.842$ fm, so $r_{ij}=a|\bm n_i-\bm n_j|$ and $\rho_0=a^{-3}\simeq0.160~\mathrm{fm}^{-3}$.
The Coulomb sum includes every proton pair, with $k_C=1.44~\mathrm{MeV\,fm}$, without a cutoff or periodic images. At fixed $A=129$, the nominal freeze-out density is
\begin{equation}
 \frac{\rhof}{\rho_0}=\frac{A}{L^3}.
 \label{eq:density}
\end{equation}
For $L=7,8,9,10,$ and 11, the density ratios are 0.3761, 0.2520, 0.1770, 0.1290, and 0.0969.
We thus vary the nominal density at fixed particle number.

We sample the coordinates with local Metropolis updates that conserve particle number \cite{Metropolis1953}.
Each proposal chooses an occupied site and one of the six lattice directions.
If the direction points outside the open box, nothing changes. Otherwise, the nucleon can exchange places with a neighboring vacancy or a nucleon of the other species. Equal states also give a null move.
For a proposal that changes the configuration, the acceptance probability is
\begin{equation}
 \alpha(\Delta U,T)=\min\left[1,e^{-\Delta U/T}\right].
 \label{eq:metropolis}
\end{equation}
One sweep consists of $A$ proposals.
These local exchanges conserve the number of each species, as in Kawasaki dynamics \cite{Kawasaki1966}. Single-spin updates in Glauber dynamics \cite{Glauber1963} would change the corresponding conserved quantity.
A sweep measures progress along a Monte Carlo trajectory.
Its duration has no physical calibration for an expanding nucleus.

\subsection{Sampling and consistency checks}

For each nucleus and lattice size, we scan 71 temperatures from 1.0 to 8.0 MeV in steps of 0.1 MeV.
At each point we record local transitions along six chains. Each chain contributes 100 thermalization windows and four production windows of 500 sweeps each, for a total of 50\,000 thermalization sweeps and 2000 recorded production sweeps per chain.
Only chain~0 also has a geometric record for each window.

A separate sample contains 2000 fragmentation events per temperature and lattice size for each nucleus.
Successive events are separated by ten sweeps.
The records include the individual fragment masses, multiplicities, mass yields, and ranks.
These events are distinct from the sweeps used to estimate transfer entropy.

As a consistency check, we reconstructed the corrected pairwise transfer entropy $\Tpw$ defined below by averaging the 24 production-window estimates at each temperature.
For every scan, the reconstructed and original curves have a Pearson correlation above 0.99999 over the 71 temperatures and peak at the same grid point.
The largest pointwise difference relative to the original value ranges from 0.56\% to 2.84\% across scans.
At the peaks, the ratio of the original estimate to its reported uncertainty ranges from about 20 to 89.

This agreement checks the reconstruction.
Assessing equilibration and statistical precision also requires information about the individual chains.
Each chain has only four recorded production windows.
Random seeds, initialization histories, software versions, and integrated autocorrelation times were unavailable.
Longer runs would allow blocking and autocorrelation analyses of the sampling errors \cite{FlyvbjergPetersen1989,Wolff2004}.

\subsection{Fragments and conventional indicators}

For each sampled configuration we draw thermal momenta from the Maxwell--Boltzmann distribution. We include no collective radial flow, which has been studied separately in microcanonical lattice-gas calculations \cite{DasFlow2001}. Each Cartesian component obeys
\begin{equation}
 p_{i\mu}\sim \mathcal N(0,m_NT),\qquad m_N=938~\mathrm{MeV}.
\end{equation}
Bauer et al.\ modeled proton-induced fragmentation by breaking lattice bonds with a prescribed probability \cite{Bauer1985}.
Pan and Das Gupta used the relative kinetic energy of neighboring nucleons to decide which bonds survive \cite{PanDasGuptaPLB1995}. Here, two unlike nearest neighbors form a Hill bond if their relative kinetic energy is smaller than the magnitude of their attraction \cite{Hill1955,PanDasGupta1998},
\begin{equation}
 \frac{|\bm p_i-\bm p_j|^2}{4m_N}+\epsilon_{pn}<0.
 \label{eq:hill}
\end{equation}
The connected components of the bond graph define the Hill fragments.
As in other lattice cluster definitions \cite{ConiglioKlein1980}, neighboring occupied sites need not belong to the same fragment.
We denote the largest mass number by $\amax$ and the total number of fragments by $M$. The intermediate-mass-fragment (IMF) multiplicity $N_{\mathrm{IMF}}$ counts fragments with $4\le A_\alpha\le20$.

The kinetic energy matters even for the caloric curve of a small lattice gas \cite{DasCaloric2001}.
We use the total event energy $E=U+K$, where $K=\sum_{i,\mu}p_{i\mu}^2/(2m_N)$.
With $k_B=1$, the canonical heat capacity per nucleon is
\begin{equation}
 \frac{C_V}{A}=\frac{\langle E^2\rangle-\langle E\rangle^2}{AT^2}.
 \label{eq:cv}
\end{equation}
The kinetic contribution gives the classical high-temperature baseline $C_V/A=3/2$.
Equation~\eqref{eq:cv} is nonnegative. Evidence for negative heat capacity in excited nuclei comes from a microcanonical analysis \cite{DAgostino2000}, where reconstructing energy fluctuations at freeze-out from fragment partitions requires additional assumptions \cite{GulminelliEnergy2005}.

To characterize the event-to-event variation in multiplicity, we calculate the Shannon entropy \cite{Shannon1948} of the probability distribution $P(M)$,
\begin{equation}
 H_M=-\sum_M P(M)\ln P(M).
 \label{eq:hm}
\end{equation}
We write $T_H$ for the temperature at which $H_M$ is largest.
This observable uses the full distribution of $M$.
The temperature derivative of its mean, studied alongside the heat capacity in canonical fragmentation models \cite{IsospinCTM2025}, measures a different aspect of the breakup.

For the Zipf analysis, $A_r$ is the mass number of the $r$th largest Hill fragment in an event.
We set $A_r=0$ if the event contains fewer than $r$ fragments.
For ranks 1 through 10 we average $A_r$ over all 2000 events.
Whenever at least three ranks have positive mean masses, we fit $\ln\langle A_r\rangle$ against $\ln r$ by unweighted least squares over those ranks, using
\begin{equation}
 \langle A_r\rangle\propto r^{-\lambda}.
 \label{eq:zipf}
\end{equation}
We choose the grid temperature that minimizes $|\lambda-1|$ and denote it by $T_{\mathrm{Zipf}}$.
At each of the ten selected points, every event contains all ten ranks and the fits give $R^2=0.985$--0.999.
As a check, we repeated the analysis using only ranks present in at least 1000 events and requiring at least four such ranks and $R^2\ge0.98$.
All ten selected temperatures remained unchanged.

An approximately inverse relation between mass and rank has been observed near maximal fluctuations in light nuclear systems \cite{Ma2005}.
A fragment-size distribution with an exponent near two can itself generate this relation \cite{Campi2005}, and critical percolation need not yield an exact inverse rank law \cite{Paech2007}.
We therefore use $\lambda\simeq1$ as an empirical marker.
A linear fit on logarithmic axes alone cannot establish a power law \cite{Clauset2009}.

For both nuclei at $L=11$, the unrestricted maximum of $\langle N_{\mathrm{IMF}}\rangle$ occurs at 1.1 MeV, where the largest fragment also changes abruptly.
To separate this low-temperature behavior from the main crossover, we locate the maximum of $\langle N_{\mathrm{IMF}}\rangle$ over $T\ge\Tpeak$, where $\Tpeak$ is the transfer-entropy peak temperature defined below.
We denote the temperature of this restricted maximum by $T_{\mathrm{IMF}}^{>}$.
Its offset from $\Tpeak$ is nonnegative by construction.

\section{Information-theoretic observables}

\subsection{Pairwise transfer entropy}

Marko distinguished the two directions of information flow between coupled systems \cite{Marko1973}.
Following Schreiber \cite{Schreiber2000}, we define the transfer entropy for a directed nearest-neighbor pair $j\to i$ over one sweep as the conditional mutual information
\begin{align}
 \mathcal T_{j\to i}
 &=I[s_i(t+1);s_j(t)\mid s_i(t)]\nonumber\\
 &=\sum_{a,b,c}p(a,b,c)
 \ln\frac{p(a\mid b,c)}{p(a\mid b)},
 \label{eq:te}
\end{align}
where $a=s_i(t+1)$, $b=s_i(t)$, and $c=s_j(t)$. Each variable takes three values, giving 27 possible triples.
Each sweep contributes $6L^2(L-1)$ directed nearest-neighbor pairs in the open box. Within a window we pool the counts over these pairs and all sweeps before evaluating Eq.~\eqref{eq:te}.
This procedure gives the predictive gain for a sample drawn from the pooled distribution.
Averaging separate estimates for individual edges would generally give a different value in a heterogeneous system.
We use natural logarithms and report the result in nats per directed edge per sweep.

Sparse counts can inflate plug-in estimates of transfer entropy, especially in rare coordination groups \cite{Paninski2003,Kirkley2025}.
To reduce finite-sample bias, we shuffle the neighbor history and subtract the mean estimate obtained from these surrogates \cite{MarschinskiKantz2002},
\begin{equation}
 \Tpw=\mathcal T_{\mathrm{raw}}-
 \left\langle\mathcal T_{\mathrm{shuffle}}\right\rangle.
 \label{eq:tecorrected}
\end{equation}
We use five shuffles for each diagnostic window and ten for the main estimate.
We denote the corrected value by $\Tpw$ and the temperature where the main curve reaches its maximum by $\Tpeak$.
All peak locations refer to the sampled grid with spacing 0.1 MeV.
The reported vertical uncertainties describe the heights of the curves.
Estimating the uncertainty in a peak temperature would require locating the maximum in repeated scans.

\subsection{Coordination-resolved information}

To see where the local predictability changes, we group each target by its number $k_i$ of occupied nearest neighbors before the sweep. The groups are
\begin{equation}
 \begin{aligned}
  \text{low}:&\ k=0,1,\\
  \text{intermediate}:&\ k=2,3,4,\\
  \text{high}:&\ k=5,6.
 \end{aligned}
 \label{eq:regions}
\end{equation}
We recompute Eq.~\eqref{eq:te} and its shuffle correction separately within each group.
A cluster surface can contain many sites with intermediate coordination, but so can a neck, a small cluster, or an internal defect.
Vacancies also enter the count as possible targets. Since each group has its own normalized distribution, the three estimates do not add up to the pooled value.

We compare the three groups at the peak temperature of the pooled curve for each nucleus and density.
For each group, we average the four production windows within a chain and report the standard error across the six chain means.

\subsection{Local transition statistics during thermalization}

The 27 counts in each window let us compare local changes during thermalization with those in production. For normalized distributions $p$ and $q$, we use $\dkl(p\Vert q)=\sum_{x:p_x>0}p_x\ln(p_x/q_x)$ and define the Jensen--Shannon divergence \cite{Lin1991} by
\begin{align}
 \djs(p,q)&=\frac12\dkl(p\Vert m)+\frac12\dkl(q\Vert m),\\
 m&=\frac12(p+q).
 \label{eq:js}
\end{align}
At $L=9$ and each nucleus's $\Tpeak$, we pool the counts from all 24 production windows to form the reference $p_{\mathrm{prod}}^{27}$. We then calculate the divergence of each of those windows from the pooled reference.
The interval from zero to the 95th percentile of these 24 divergences defines the production band. It describes the observed spread among windows that also contribute to the reference.

For each chain, we find the first run of three consecutive thermalization windows satisfying
\begin{equation}
 \djs(p_t^{27},p_{\mathrm{prod}}^{27})
 \le q_{0.95}^{\mathrm{prod}}.
 \label{eq:entry}
\end{equation}
We mark the end of the first window in that run.
Later windows can leave the band again. For chain~0 we also track the connected components of occupied nearest-neighbor sites.
This geometric definition uses coordinates alone, whereas the Hill criterion in Eq.~\eqref{eq:hill} also depends on momenta.

\begin{figure*}[t]
 \includegraphics[width=\textwidth]{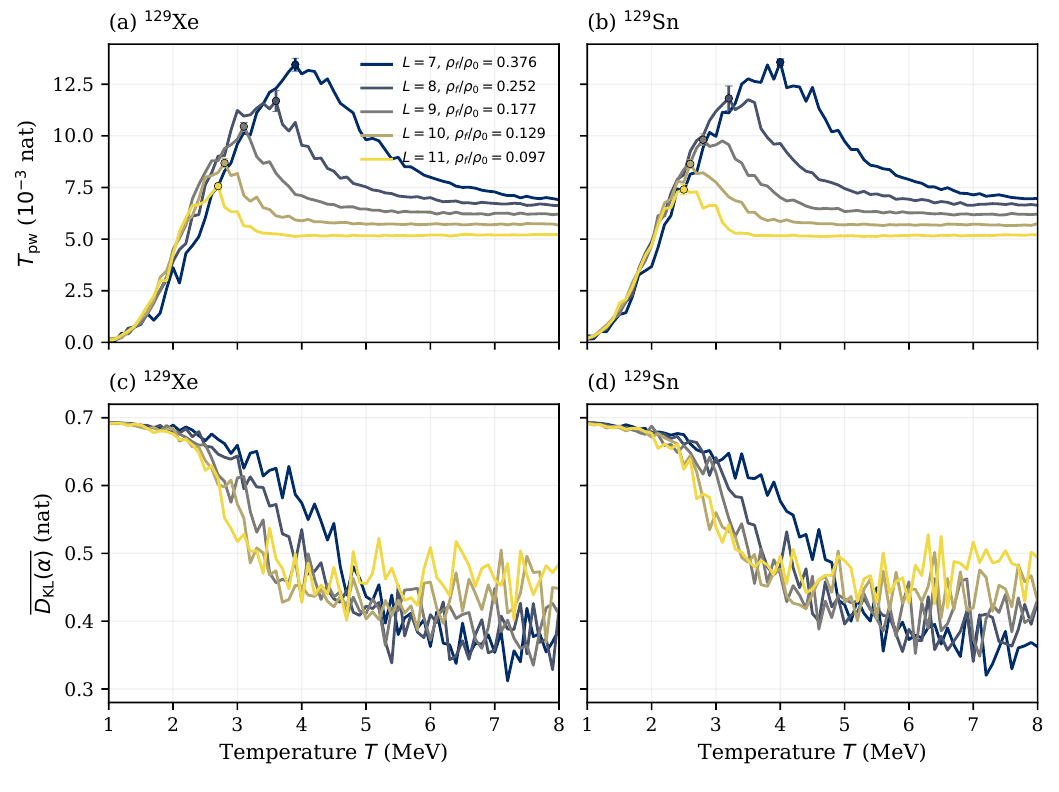}
 \caption{Temperature dependence of the two information measures for $^{129}$Xe (left) and $^{129}$Sn (right). (a) and (b) Shuffle-corrected nearest-neighbor transfer entropy $\Tpw$. Circles locate the maxima on the temperature grid. Vertical error bars give the reported uncertainties in peak height. (c) and (d) Mean divergence of the Metropolis acceptance probability from a fair coin, calculated per valid proposal using Eq.~\eqref{eq:proposalKL}. Each lattice size $L$ corresponds to a different density at fixed $A=129$.}
 \label{fig:information}
\end{figure*}

\subsection{Kullback--Leibler divergence for Metropolis proposals}

For a valid proposal with acceptance probability $\alpha$, we compute
\begin{equation}
 d_{\mathrm{KL}}(\alpha)=
 \alpha\ln(2\alpha)+(1-\alpha)\ln[2(1-\alpha)]
 \label{eq:proposalKL}
\end{equation}
with $0\ln0=0$.
This is the Kullback--Leibler divergence of a Bernoulli distribution with success probability $\alpha$ from a fair coin \cite{KullbackLeibler1951}.
It vanishes at $\alpha=1/2$ and reaches $\ln2$ when the outcome is certain. We evaluate Eq.~\eqref{eq:proposalKL} for each proposal that can change the configuration and then average the results.
Evaluating it at the mean acceptance probability would give a different quantity.

Attempts that cross the boundary or exchange equal states are excluded from this average.
The diagnostic windows report the number of accepted moves divided by the number of valid proposals.
For the overall acceptance fraction used below, we divide the number of accepted moves by all attempts, including null moves. We use the proposal divergence to monitor the sampling algorithm.
It compares acceptance probabilities within a run and does not compare equilibrium ensembles at different temperatures.

\section{Numerical Results}

\subsection{Global information curves and characteristic temperatures}

The corrected transfer entropy has a broad maximum in every scan [Fig.~\ref{fig:information}(a) and (b)].
As $L$ increases from 7 to 11, the peak moves from 3.9 to 2.7 MeV in $^{129}$Xe and from 4.0 to 2.5 MeV in $^{129}$Sn.
The peak height falls from $1.3446\times10^{-2}$ to $7.566\times10^{-3}$ nat in Xe and from $1.3568\times10^{-2}$ to $7.401\times10^{-3}$ nat in Sn. These decreases of 43.7\% and 45.5\%, respectively, occur as vacancies make up an increasing fraction of the sampled sites.

\begin{table*}[t]
\caption{Characteristic temperatures in MeV, taken from the 0.1-MeV grid. $T_H$ is the multiplicity-entropy peak, $T_{\mathrm{Zipf}}$ gives the smallest $|\lambda-1|$ in Eq.~\eqref{eq:zipf}, and $T_{\mathrm{IMF}}^{>}$ is the transition-branch maximum selected only for $T\ge\Tpeak$. This lattice sequence changes the density at fixed $A=129$.}
\label{tab:temperatures}
\begin{ruledtabular}
\begin{tabular}{cccccccc}
System & $L$ & $\rhof/\rho_0$ & $\Tpeak$ & $T_{C_V}$ & $T_H$ & $T_{\mathrm{Zipf}}$ & $T_{\mathrm{IMF}}^{>}$\\
\hline
$^{129}$Xe & 7  & 0.3761 & 3.9 & 4.2 & 4.2 & 4.8 & 5.1\\
             & 8  & 0.2520 & 3.6 & 3.5 & 3.7 & 4.0 & 4.3\\
             & 9  & 0.1770 & 3.1 & 3.4 & 3.4 & 3.5 & 3.7\\
             & 10 & 0.1290 & 2.8 & 2.7 & 3.0 & 3.1 & 3.4\\
             & 11 & 0.0969 & 2.7 & 2.6 & 3.1 & 2.9 & 3.0\\
\hline
$^{129}$Sn & 7  & 0.3761 & 4.0 & 4.1 & 4.6 & 4.7 & 5.0\\
             & 8  & 0.2520 & 3.2 & 3.2 & 3.9 & 4.0 & 4.1\\
             & 9  & 0.1770 & 2.8 & 3.3 & 3.3 & 3.5 & 3.7\\
             & 10 & 0.1290 & 2.6 & 2.8 & 3.3 & 3.2 & 3.2\\
             & 11 & 0.0969 & 2.5 & 2.7 & 2.7 & 2.9 & 3.0\\
\end{tabular}
\end{ruledtabular}
\end{table*}

The proposal divergence starts near $\ln2$ at 1 MeV, decreases through the crossover, and levels off at higher temperatures [Fig.~\ref{fig:information}(c) and (d)].
Small local maxima occur within 0.2 MeV of $\Tpeak$ in all ten scans.
For instance, in Sn at $L=10$ the divergence rises from 0.630 nat at 2.5 MeV to 0.644 nat at 2.6 MeV and falls to 0.620 nat at 2.7 MeV.
These narrow features sit on a declining background. Over the full 71-point grid, the Pearson correlation between the proposal divergence and the overall acceptance fraction ranges from $-0.98$ to $-0.93$.
The broad trend thus closely tracks the behavior of the Metropolis proposals.

\begin{figure*}[t]
 \includegraphics[width=\textwidth]{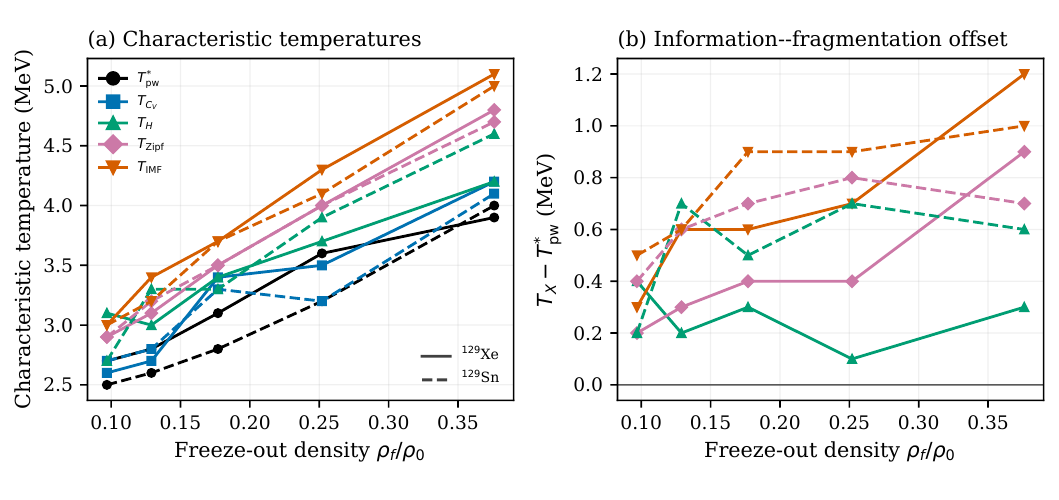}
 \caption{(a) Characteristic temperatures from Table~\ref{tab:temperatures} versus nominal freeze-out density. Solid and dashed lines connect the grid values for Xe and Sn, respectively. (b) Temperature offsets relative to $\Tpeak$. A positive offset denotes a higher temperature. The legend uses $T_{\mathrm{IMF}}$ for the restricted marker $T_{\mathrm{IMF}}^{>}$, whose offset is nonnegative by definition.}
 \label{fig:offsets}
\end{figure*}

The heat-capacity maximum falls below $\Tpeak$ in three scans, coincides with it in one, and lies above it in six (Table~\ref{tab:temperatures}).
The three negative offsets are all $-0.1$ MeV and occur in Xe at $L=8,10,$ and 11. The two peaks coincide in Sn at $L=8$.

\subsection{Temperature offsets of the fragmentation markers}

The multiplicity-entropy and Zipf markers lie above $\Tpeak$ in every scan [Fig.~\ref{fig:offsets}].
In Xe, $T_H-\Tpeak$ ranges from 0.1 to 0.4 MeV and $T_{\mathrm{Zipf}}-\Tpeak$ from 0.2 to 0.9 MeV. In Sn, the corresponding ranges are 0.2--0.7 and 0.4--0.8 MeV. Both markers are selected independently of $\Tpeak$.
The smallest separation is just one grid step, in Xe at $L=8$.

\begin{figure*}[t]
 \includegraphics[width=\textwidth]{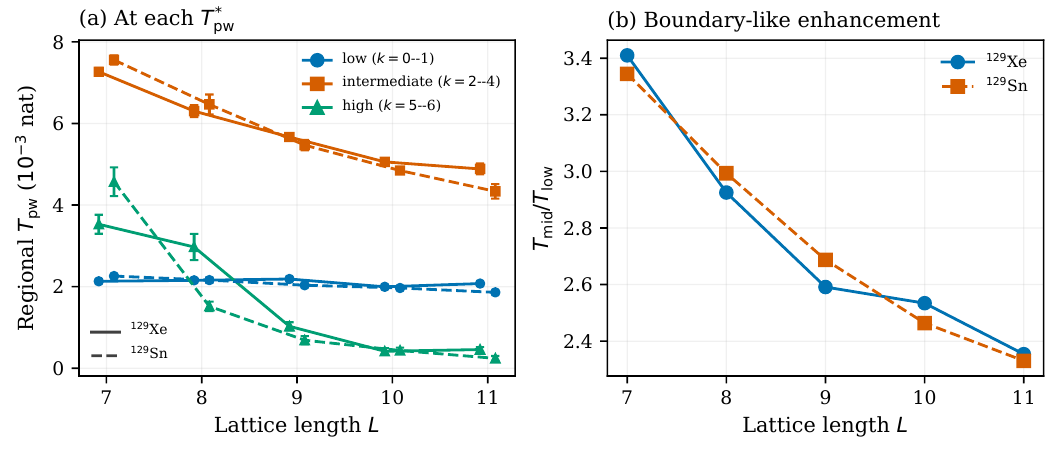}
 \caption{Transfer entropy at the peak temperature of the pooled curve for each nucleus and density. (a) Estimates for targets with low ($k=0$--1), intermediate ($k=2$--4), and high ($k=5$--6) coordination before the sweep. The error bars are standard errors across six chain means. Xe (solid) and Sn (dashed) are displaced slightly along the horizontal axis for clarity. (b) Ratio of the intermediate- to low-coordination estimates.}
 \label{fig:coordination}
\end{figure*}

The restricted IMF maximum also lies above $\Tpeak$ in all ten scans.
The selection rule excludes lower temperatures, so this agreement provides no independent evidence for the ordering.
More generally, observables sensitive to energy, the largest fragment, and the full partition can select different parts of a broad transition region in a finite system \cite{Chomaz2001,GulminelliChomaz2005,Lin2019}.

At fixed $L$, the Sn--Xe difference in $\Tpeak$ changes sign between $L=7$ and 8.
Its values for $L=7$ through 11 are $+0.1$, $-0.4$, $-0.3$, $-0.2$, and $-0.2$ MeV. The two peak heights differ by less than twice the quadrature sum of their reported uncertainties at each density.
To quantify the uncertainty in the temperature shift itself, we would need repeated scans on a finer grid. Replacing four protons by neutrons changes both the Coulomb contribution and the number of possible unlike pairs while leaving $\epsilon_{pn}$ fixed.

\subsection{Transfer entropy at intermediate coordination}

At the global peak temperature, sites with two to four occupied neighbors have the largest transfer entropy per sample for both nuclei at all five densities [Fig.~\ref{fig:coordination}(a)].
The intermediate group gives about $(4.3$--$7.6)\times10^{-3}$ nat, compared with $(1.9$--$2.3)\times10^{-3}$ nat for the low-coordination group. The high-coordination estimate falls well below the intermediate value in dilute boxes, where highly coordinated targets are rare.

\begin{figure*}[t]
 \includegraphics[width=\textwidth]{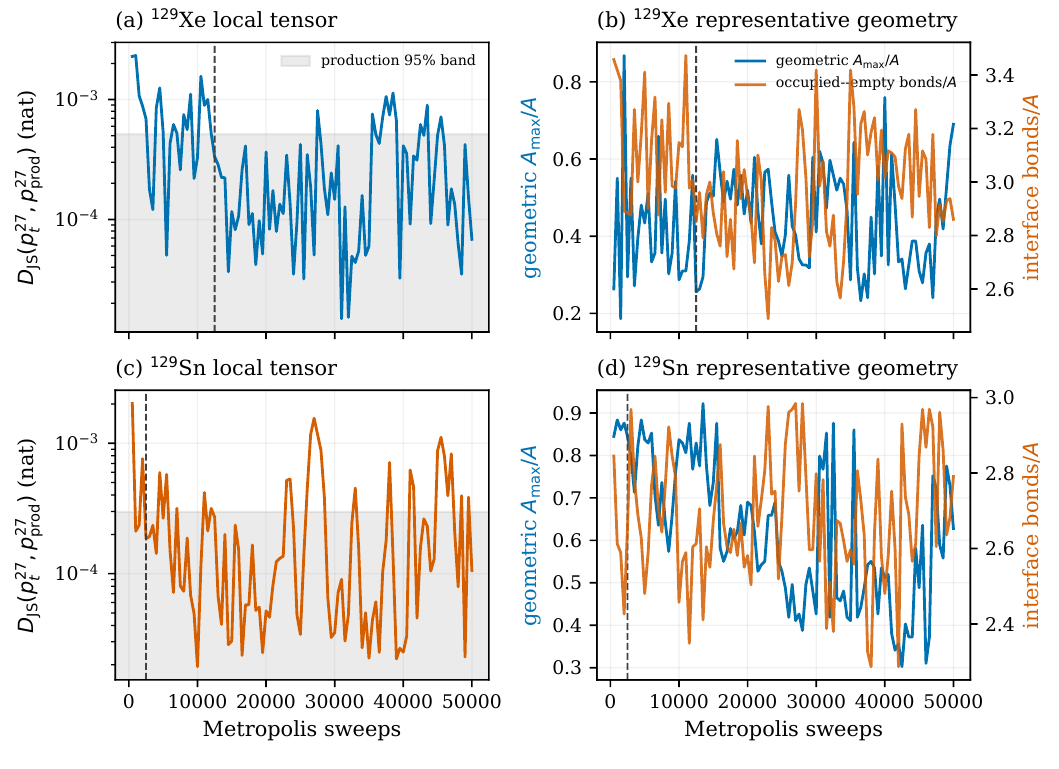}
 \caption{Thermalization of chain~0 at $L=9$ and each nucleus's $\Tpeak$. (a) and (c) Jensen--Shannon divergence of the local transition distribution in each 500-sweep window from the pooled six-chain production reference. The shading extends to the 95th percentile of the 24 production-window divergences. The dashed line marks the end of the first of three consecutive windows inside this band. (b) and (d) Fraction of nucleons in the largest geometrically connected component and number of occupied--empty bonds per nucleon. Geometric connectivity uses occupied nearest neighbors regardless of their momenta.}
 \label{fig:relaxation}
\end{figure*}

The ratio $\Tpw^{\mathrm{mid}}/\Tpw^{\mathrm{low}}$ decreases from 3.41 to 2.35 in Xe and from 3.34 to 2.33 in Sn as $L$ increases [Fig.~\ref{fig:coordination}(b)].
One possible explanation is that a sparse neighborhood offers few clues about the next state, while a densely surrounded site has few ways to change. A partially coordinated site can have both a structured neighborhood and several possible rearrangements.

Figure~\ref{fig:coordination} compares all groups at a common temperature within each scan.
When we track the intermediate group across the full temperature range, its own peak coincides with $\Tpeak$ in only three of the ten scans.
For example, in Sn at $L=11$ the two temperatures are 3.0 and 2.5 MeV, respectively.
The temperature of the pooled maximum therefore cannot be inferred from the intermediate group alone.
Identifying a surface contribution would also require a geometric definition of the interface and the fraction of samples belonging to it.

\subsection{Local transition statistics and cluster geometry}

Figure~\ref{fig:relaxation} follows chain~0 at $L=9$, the only chain with synchronized geometric data.
At the respective peak temperatures of 3.1 MeV in Xe and 2.8 MeV in Sn, the upper edges of the production bands are $5.13\times10^{-4}$ and $2.97\times10^{-4}$ nat. For chain~0, the first window in a run of three inside the band ends at 12\,500 sweeps in Xe and 2500 sweeps in Sn.
The largest connected component and the number of occupied--empty bonds continue to fluctuate after these windows.

Both trajectories later leave and reenter the band. Applying the same criterion to the local records of all six chains gives first entries ranging from 1000 to 12\,500 sweeps in Xe and from 2000 to 10\,000 sweeps in Sn.
The ranges overlap substantially. Geometry can fluctuate even in equilibrium, and the other five chains lack matching geometric histories.
The two examples thus leave open which observables relax faster.

\subsection{Low-temperature branch differences}

At low temperatures, neighboring grid points sometimes give very different fragment partitions.
In Xe at $L=9$, $\langle\amax\rangle/A$ drops from 0.992 at 1.0 MeV to 0.440 at 1.1 MeV.
In Sn at $L=8$, it rises from about 0.337 at 1.1 MeV to 0.868 at 1.2 MeV.
These changes far exceed the reported errors of the event means and occur well below the crossover summarized in Table~\ref{tab:temperatures}.

Compact and segregated configurations can compete in a finite charged lattice gas \cite{Lehaut2010}.
The observed jumps could also reflect chains trapped in different configurations by local exchanges.
Without the initial states or evidence of repeated transitions between branches, the equilibrium weights remain unknown. Independent runs starting from compact and dispersed states, combined with multicanonical sampling or replica exchange \cite{BergNeuhaus1992,HukushimaNemoto1996}, would test whether the branch populations are reproducible.

\section{Discussion}

Why might transfer entropy peak at a lower temperature than multiplicity entropy?
The two quantities capture different kinds of variation.
A neighbor can be especially useful for predicting a local change while large clusters still persist.
The multiplicity entropy $H_M$ reaches its maximum where the effective number of multiplicity values, $\exp(H_M)$, is largest.
This number depends on how the events are distributed among multiplicities.
A rare event can extend the observed range of $M$ with little effect on $H_M$. The two maxima can thus be separated within a single broad crossover.

The enhanced predictive gain at intermediate coordination suggests a role for rearrangements near cluster boundaries.
Two qualifications matter here.
A coordination count includes internal defects and small clusters, and the predictive gain attributed to one neighbor can involve dependencies among several sites \cite{James2016}.
A direct test would classify targets by their position relative to a geometrically defined surface and compare sites of equal coordination inside and outside that surface.

The ordering $\Tpeak<T_H$ and $\Tpeak<T_{\mathrm{Zipf}}$ refers to temperature.
Predictive information and causal effects are distinct \cite{LizierProkopenko2010}.
Two samplers can yield the same canonical distribution yet produce different correlations over a sweep.
Comparing local and nonlocal exchanges at fixed thermodynamic conditions would test how strongly the peak depends on the update rule. Varying the prediction lag and conditioning on longer target histories would test the one-sweep approximation \cite{Wibral2013,Papapetrou2013}.

The clearest density trend is the monotonic decrease of $\Tpeak$ as the box expands.
Other markers show exceptions.
For example, $T_H$ in Xe rises from 3.0 to 3.1 MeV between $L=10$ and 11. At fixed $A$, increasing $L$ changes the vacancy fraction, the geometry of the boundary, and the distances between protons.
A finite-size scaling study \cite{BinderLandau1984} would require varying $A$ and $L$ together at approximately fixed density and proton fraction, with explicit treatment of the long-range Coulomb interaction.

Our fragment observables refer to primary Hill fragments, whereas sequential decay can modify fluctuation observables and charge asymmetries in collision calculations \cite{Deng2026}.
A direct test of predictive power would also need local histories and later fragment partitions recorded along the same trajectories.

The smallest observed offset illustrates the limits of the present statistics.
For Xe at $L=8$, the full samples give $\Tpeak=3.6$ MeV and $T_H=3.7$ MeV. Omitting one chain at a time from the reconstructed transfer-entropy curve gives peak temperatures from 3.4 to 3.6 MeV.
Computing $H_M$ separately from the first and last 1000 events gives maxima at 4.1 and 3.7 MeV. These checks illustrate sampling sensitivity. Estimating confidence intervals for the difference requires independent replicas of both measurements.
Histogram reweighting can refine equilibrium estimates when neighboring ensembles overlap \cite{FerrenbergSwendsen1988}, but the transition probabilities entering transfer entropy also depend explicitly on temperature.

\section{Summary and outlook}

In all ten scans of $^{129}$Xe and $^{129}$Sn, the nearest-neighbor transfer entropy peaks at a lower grid temperature than either the multiplicity entropy or the Zipf marker.
The offsets are 0.1--0.7 MeV for multiplicity entropy and 0.2--0.9 MeV for the Zipf marker.
The heat-capacity peak has no fixed position relative to the transfer-entropy peak.

At the peak of the pooled curve, sites with two to four occupied neighbors show the greatest predictive gain per sample.
Their transfer entropy is 2.35--3.41 times that of sites with at most one occupied neighbor in Xe and 2.33--3.34 times as large in Sn.
This pattern motivates a direct comparison of surface and interior sites at matched coordination.

We propose repeating the scans with different update rules and independent initial configurations.
This would show whether the temperature ordering survives changes in the sampling dynamics and help resolve the competing fragment patterns at low temperature. Relating the local signal to the timing of nuclear breakup would require a dynamical model with a physical time scale.

\acknowledgments
This work was supported by the Inner Mongolia Natural Science Foundation (Grant No. 2026MS0848) and the Research Foundation for Advanced Talents of Inner Mongolia Normal University (Grant No. 2025YJRC008).

\bibliography{references}

\end{document}